\documentclass{article}

\usepackage[dblblindworkshop, final]{neurips_2026}
\workshoptitle{AI for Drug Discovery: Bridging the Translation Gap}

\usepackage[utf8]{inputenc} 
\usepackage[T1]{fontenc}    
\usepackage{hyperref}       
\usepackage{url}            
\usepackage{booktabs}       
\usepackage{amsfonts}       
\usepackage{nicefrac}       
\usepackage{microtype}      
\usepackage{xcolor}         
\usepackage{graphicx} 
\usepackage{multirow}
\usepackage{amsmath}
\usepackage{amssymb}

\newif\ifrevision \revisiontrue

\definecolor{frameblue}{HTML}{275DAD}
\definecolor{frameorange}{HTML}{E57A44}
\hypersetup{colorlinks=true,linkcolor=frameblue,citecolor=frameblue,urlcolor=frameblue}

\title{EPIC: Epitope--Paratope Interleaved Contact Learning for Antibody--Antigen Interface Prediction}

\author{%
  Yijingxiu Lu\textsuperscript{*,\textdagger},
  Yin Li\textsuperscript{*},
  Wuyu Yang\textsuperscript{*},
  Xinyu Chen,
  Tianyuan Wang\textsuperscript{\textdagger} \\
  Clickmab Biotechnology \\
  \texttt{solanoon0113@gmail.com}, \texttt{wangtianyuan@clickmab.com} \\
  {\normalfont\small \textsuperscript{*}Equal contribution.\quad
  \textsuperscript{\textdagger}Corresponding authors.}
}

\begin{document}

\maketitle

\begin{abstract}
Predicting antibody--antigen interfaces directly from sequence is challenging because residue--residue contacts are sparse, the interface depends on the specific antibody--antigen pair, and predictions must remain consistent between residue-pair contacts and residue-level binding sites. We present EPIC, a geometry-aware multi-task framework for predicting antibody--antigen contacts, paratopes, and epitopes from sequence inputs. EPIC combines pretrained protein language model representations with sequence-derived geometry obtained from predicted monomer structures, without requiring experimentally determined structures at inference time. Its geometry-aware interleaved interaction block integrates dense sequence self-attention with geometry-aware self-attention over local distance, direction, and relative-orientation features, and uses contact-gated cross-attention to enable information exchange conditioned on the specific antibody--antigen pair. A low-rank pair decoder models residue-pair interactions, while pairwise contact supervision and antibody- and antigen-side marginal supervision jointly constrain a shared representation of the interface. Task-specific readouts produce contact, paratope, and epitope predictions. We evaluate EPIC on SAbDab2, with additional evaluation on AsEP to assess out-of-distribution generalization. EPIC achieves the best contact AUROC and recall, matches a dedicated sequence-only predictor in paratope AUROC, and trails methods using experimental structures in epitope ranking. These results show that interleaving pretrained sequence representations with predicted geometric priors enables a unified framework for jointly predicting epitopes, paratopes, and residue--residue contacts from antibody--antigen sequences.
\end{abstract}

\section{Introduction}

Accurate characterization of antibody--antigen interfaces provides structural hypotheses for molecular recognition, binding-site localization, and residue-level constraints for complex modeling. However, predicting these interfaces remains challenging because antibody--antigen interactions are sparse and partner-specific, experimentally resolved complex structures remain limited, and binding can involve conformational rearrangements that are difficult to capture computationally \citep{mccoy2024comparison,yin2024evaluation}. These limitations are particularly relevant in practical settings, where sequence information is readily available but reliable complex structures are often unavailable. Biologically, the epitope and paratope form the two complementary sides of the same binding interface, while residue--residue contacts specify their direct interactions; epitope, paratope, and contact prediction are therefore intrinsically coupled aspects of antibody--antigen interface prediction.

Recent antibody-aware approaches have incorporated bipartite graphs, multimodal interaction modeling, and cross-attention to capture partner-specific interactions \citep{liu2024asep,wang2024mipe,ahmed2026epiformer}. Despite this progress, many existing methods rely on experimentally resolved or otherwise explicit structural information, which limits their applicability when only antibody and antigen sequences are available. In addition, predictions at the epitope, paratope, and residue-pair levels are often modeled with partially independent objectives or readouts, even though they describe the same physical interface. Such decoupling can lead to inconsistent predictions across tasks and may cause optimization or model selection to favor one interface resolution at the expense of another.

The central challenge is therefore to predict antibody--antigen interfaces from sequence while preserving consistency between pairwise contacts and residue-level binding sites. To this end, we introduce \textbf{EPIC}, an epitope--paratope interleaved contact learning framework that integrates pretrained sequence representations with sequence-derived intra-chain geometric information and jointly models epitope, paratope, and residue-pair contacts. Our main contributions are as follows:
\begin{itemize}
\item We propose EPIC, a sequence-only framework that jointly predicts epitopes, paratopes, and residue-pair contacts as complementary views of the antibody--antigen interface. Its \textit{Geometry-Aware Interleaved Interaction Block} integrates PLM representations, sequence-derived local geometry, and cross-chain attention to model partner-specific interactions.

\item We design a \textit{Symmetric Low-Rank Pair Decoder} that supports contact prediction and residue-level readouts through a shared pairwise representation. Joint supervision promotes strong agreement between contact-derived and residue-level predictions ($\rho\approx0.97$--$0.99$; Appendix~\ref{app:consistency}), supporting consistent interface prediction across tasks.

\item Experiments on SAbDab2 demonstrate the effectiveness of EPIC's unified architecture, with leading contact AUROC and recall and paratope AUROC comparable to a dedicated sequence-only predictor. Additional evaluation on AsEP characterizes its out-of-distribution generalization across sequence-identity groups.
\end{itemize}

\section{Related Work}

Current computational interface prediction methods can be broadly divided into three categories according to their input information: \textit{structure-based}, \textit{sequence--structure}, and \textit{sequence-only} methods. Among \textit{structure-based} approaches, ImaPEp represents candidate paratope--epitope patches as two-dimensional images derived from antibody--antigen complex structures and uses a convolutional neural network to predict their binding compatibility \citep{li2024prediction}. \textit{Sequence--structure} methods combine residue identity or learned sequence representations with geometric information: DiscoTope 3.0 integrates antigen sequence features with inverse-folding representations and surface features derived from solved or predicted structures for B-cell epitope prediction \citep{hoie2024discotope}; EpiFormer encodes antibody and antigen geometric graphs with interleaved bidirectional cross-attention for antibody-aware epitope prediction \citep{ahmed2026epiformer}; and MIPE combines sequence and structural modalities through contrastive learning while estimating an antibody--antigen interaction matrix to jointly predict paratopes and epitopes \citep{wang2024mipe}. \textit{Sequence-only} methods do not use experimentally determined
structures as model inputs during training or inference: SPPIDER-seq uses ESM-2 \citep{lin2023evolutionary} embeddings and cross-attention for partner-aware protein--protein interface-site prediction \citep{porollo2026sppider}; ParaDeep combines chain-aware bidirectional LSTMs and one-dimensional convolutions for residue-level paratope prediction directly from antibody sequences \citep{udomwong2025paradeep}; and Paraplume leverages protein-language-model embeddings for scalable, antigen-agnostic paratope prediction \citep{athenes2025paraplume}. 

\begin{figure}[t]
  \centering
  \includegraphics[width=\linewidth]{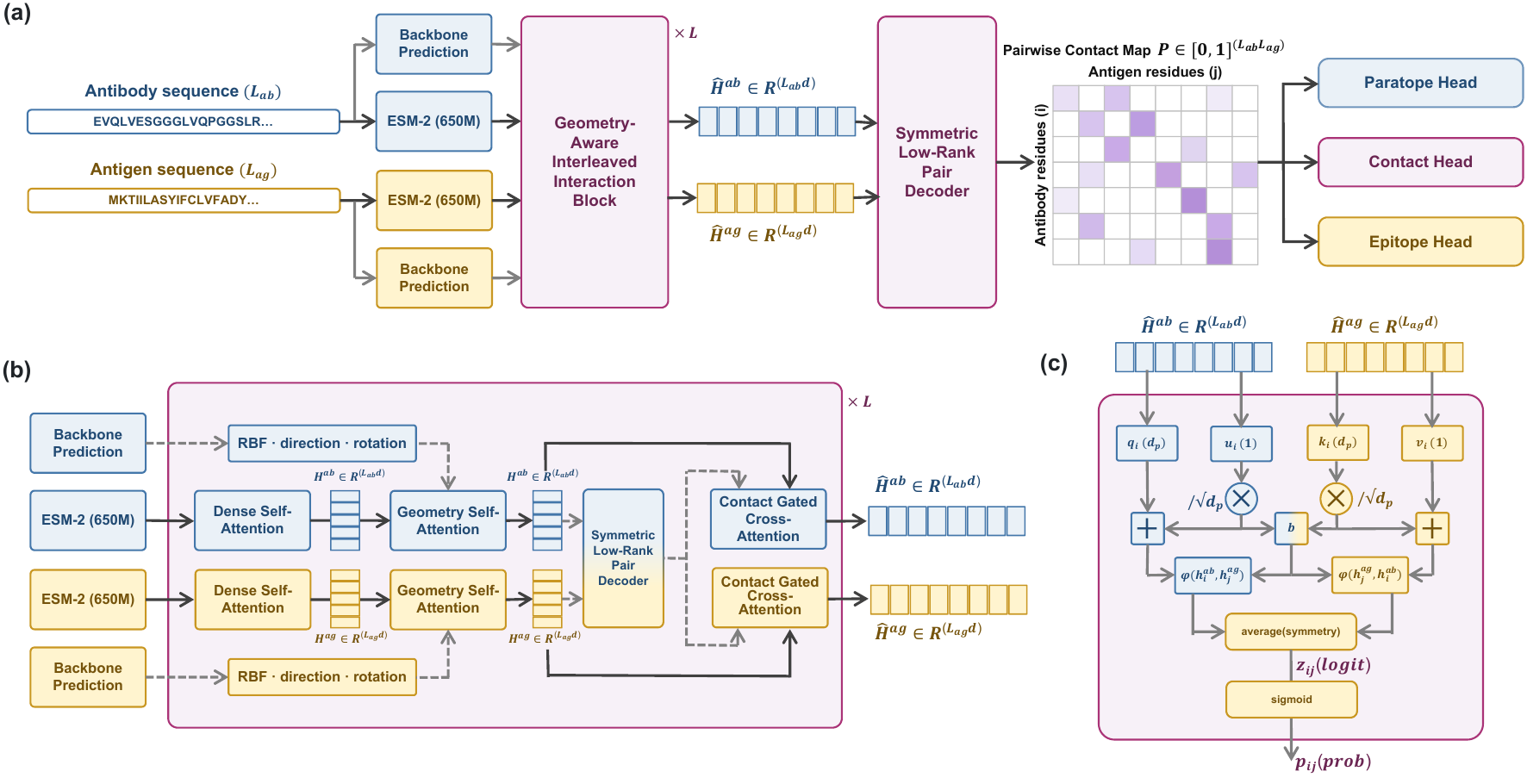}
  \caption{\textbf{Model overview of EPIC.} (a) \textbf{EPIC} combines PLM representations with geometry derived from sequence-predicted monomer backbones to jointly predict residue-pair contacts, paratopes, and epitopes. (b) The \textbf{Geometry-Aware Interleaved Interaction Block} fuses dense content self-attention with geometry-aware self-attention over distance, direction, and relative-rotation features, followed by contact-gated bidirectional cross-attention for partner-specific information exchange. (c) The \textbf{Symmetric Low-Rank Pair Decoder} computes directed antibody--antigen interaction scores and symmetrically aggregates them into residue-pair contact logits.}
  \label{fig:overview}
\end{figure}

\section{Methodology}
\subsection{Geometry-Aware Residue-Pair Contact Backbone}

Figure~\ref{fig:overview} illustrates the EPIC framework, which takes antibody and antigen sequences as input. A frozen ESM-2 model extracts residue-level embeddings, while OpenDDE \citep{aureka2026opendde} predicts the monomer structures. The N, C$\alpha$, and C backbone coordinates of these predicted structures provide the geometric information for intra-chain encoding.

The antibody and antigen representations are then processed in parallel by separate intra-chain encoders with unshared parameters. Each encoder comprises two branches: \textit{a dense sequence branch}, which applies multi-head self-attention with RoPE across the full chain, and \textit{a local geometry branch}, which derives geometric biases from the predicted backbone coordinates. Specifically, for each residue $i$, we define a right-handed local coordinate frame $(R_i,o_i)$ using its N, C$\alpha$, and C atoms, with the origin at C$\alpha$. For each ordered intra-chain residue pair $(i,j)$, we construct geometric features $g_{ij}$ that are invariant to global $\mathrm{SE}(3)$ transformations and encode inter-residue distance, local direction, relative orientation, and sequence separation:

\begin{equation}
g_{ij}
=
\left[
\operatorname{RBF}_{16}
\left(\lVert o_j-o_i\rVert_2\right),
\;
R_i^\top\operatorname{unit}(o_j-o_i),
\;
\operatorname{vec}(R_i^\top R_j),
\;
\delta_{ij}^{\mathrm{sgn}},
\;
\delta_{ij}^{\mathrm{abs}}
\right].
\label{eq:geometry-features}
\end{equation}
The encoding $\operatorname{RBF}_{16}$ is a 16-dimensional radial-basis encoding of inter-residue distance, and $\operatorname{vec}$ flattens the relative rotation matrix. We set $\operatorname{unit}(0)=0$, 
$\delta_{ij}^{\mathrm{sgn}}
=\operatorname{clip}((j-i)/32,-1,1)$, and 
$\delta_{ij}^{\mathrm{abs}}
=\operatorname{clip}(|j-i|/32,0,1)$.

The geometry branch maps $g_{ij}$ to an additive bias for each attention head and computes attention over a local graph containing self-loops and up to 32 nearest same-chain neighbors within $16 \text{\AA}$. The geometric biases modulate attention within this neighborhood to encode local spatial relationships. For chain $c\in{\mathrm{Ab},\mathrm{Ag}}$, the dense sequence branch and geometry branch produce $H_{\mathrm{dense}}^{c}$ and $H_{\mathrm{geom}}^{c}$, respectively, which are fused through a residual gate:
\begin{equation}
H_c
=
H_{\mathrm{dense}}^{c}
+
\tanh\!\left(\gamma_{\mathrm{geo}}^{c}\right)
\left(
H_{\mathrm{geom}}^{c}-X_c
\right),
\qquad
c\in\{\mathrm{Ab},\mathrm{Ag}\}
\label{eq:intra-chain-fusion}
\end{equation}
In the fusion equation, $X_c\in\mathbb{R}^{L_c\times d}$ denotes the input residue representations supplied to both branches, $L_c$ is the length of chain $c$, and $\gamma_{\mathrm{geo}}^c$ is a learnable gate parameter controlling the geometric contribution.
The resulting antibody and antigen representations, $H_{\mathrm{Ab}}$ and $H_{\mathrm{Ag}}$, are passed to the \textit{Symmetric Low-Rank Pair Decoder}. For antibody residue $i$ and antigen residue $j$, the decoder computes an intermediate contact logit $z_{ij}$:
\begin{equation}
\begin{aligned}
\phi(x,y)
&=
\frac{q(x)^\top k(y)}{\sqrt{d_p}}
+u(x)+v(y)+b, \\
z_{ij}
&=
\frac{1}{2}
\left[
\phi\left(h_i^{\mathrm{Ab}},h_j^{\mathrm{Ag}}\right)
+
\phi\left(h_j^{\mathrm{Ag}},h_i^{\mathrm{Ab}}\right)
\right]
\end{aligned}
\label{eq:pair-contact-decoder}
\end{equation}
The functions $q$ and $k$ are learned projections into a $d_p$-dimensional pair space ($d_p=128$), $u$ and $v$ are learned scalar-valued residue projections, and $b$ is a scalar bias. The directed score $\phi(x,y)$ is averaged with $\phi(y,x)$ to make the pair score invariant to exchanging its two arguments.

The intermediate contact probabilities provide additive biases for bidirectional cross-attention. For attention head $a$, the antigen-to-antibody update is
\begin{equation}
\begin{aligned}
\alpha_{ij}^{(a)}
&=\underset{j:M_{ij}=1}{\operatorname{softmax}}\!\left(
\frac{(q_i^{(a)})^\top k_j^{(a)}}{\sqrt{d_h}}
+\lambda_a\sigma(z_{ij})\right), \\
\hat{h}_i^{\mathrm{Ab},(a)}
&=\sum_{j:M_{ij}=1}\alpha_{ij}^{(a)}v_j^{(a)}, \\
q_i^{(a)}&=W_q^{(a)}h_i^{\mathrm{Ab}},\quad
k_j^{(a)}=W_k^{(a)}h_j^{\mathrm{Ag}},\quad
v_j^{(a)}=W_v^{(a)}h_j^{\mathrm{Ag}}.
\end{aligned}
\label{eq:ag2ab}
\end{equation}
The attention-head dimension is $d_h$, $W_q^{(a)}$, $W_k^{(a)}$, and $W_v^{(a)}$ are learned projection matrices, and $\lambda_a$ controls the contact bias for head $a$. The candidate mask $M_{ij}$ equals one for valid antibody--antigen residue pairs and zero otherwise, excluding padding and invalid positions. Softmax and value aggregation are performed over valid antigen residues for each antibody query. The reverse update exchanges the antibody and antigen roles and normalizes over valid antibody residues.


These modules form the Geometry-Aware Interleaved Interaction Block. We stack $L=2$ blocks and apply the Symmetric Low-Rank Pair Decoder to the final residue representations to obtain contact logits for all three tasks. Below, $h_i^{\mathrm{Ab}}$, $h_j^{\mathrm{Ag}}$, and $z_{ij}$ denote the final-block representations and logits. 
The final residue-level prediction probabilities are determined by combining
residue representations with contact evidence aggregated along the corresponding
direction in the contact map. For antibody residue $i$, the paratope prediction
probability is obtained from its residue representation and the contact evidence
from the corresponding antigen residues; for antigen residue $j$, the epitope
prediction probability is obtained analogously from its representation and the
contact evidence from the corresponding antibody residues:
\begin{equation}
\begin{aligned}
p_i^{\mathrm{para}}
&=
\sigma\!\left(
w_p^\top \operatorname{LN}\!\left(h_i^{\mathrm{Ab}}\right)
+
\operatorname{LME}_{j:M_{ij}=1}(z_{ij})
\right),\\
p_j^{\mathrm{epi}}
&=
\sigma\!\left(
w_e^\top \operatorname{LN}\!\left(h_j^{\mathrm{Ag}}\right)
+
\operatorname{LME}_{i:M_{ij}=1}(z_{ij})
\right),\\
p_{ij}
&=
\sigma\!\left(z_{ij}\right).
\end{aligned}
\label{eq:residue-readouts}
\end{equation}
The learned readout weights are $w_p,w_e\in\mathbb{R}^{d}$, and $\operatorname{LME}_{j:M_{ij}=1}(z_{ij})$ and
$\operatorname{LME}_{i:M_{ij}=1}(z_{ij})$ denote contact-logit evidence
aggregated over antigen residues and antibody residues, respectively. For a
candidate index set $S$, $\operatorname{LME}_{r\in S}(z_r)=\log\sum_{r\in
S}\exp(z_r)-\log|S|$, a log-mean-exp that combines the contact evidence over
the candidate partner residues while normalizing for their number.
The quantities $p_i^{\mathrm{para}}$, $p_j^{\mathrm{epi}}$, and $p_{ij}$
denote the predicted probabilities for the paratope, epitope, and
residue-pair contact, respectively.


To address class imbalance in epitope prediction, we combine a class-balanced
binary cross-entropy (CB-BCE) loss with two auxiliary terms: a Dice loss and
a conditional-proportion loss. The Dice loss encourages overlap between
the predicted epitope probabilities and the ground-truth labels, whereas
the conditional-proportion loss encourages the predicted epitope fraction
within each complex to match its ground-truth fraction. Both auxiliary terms
operate on the epitope probabilities $p_j^{\mathrm{epi}}$ in
Eq.~\eqref{eq:residue-readouts} and are defined in
Appendix~\ref{app:training}, Eq.~\eqref{eq:epitope-auxiliary-losses}.
The paratope classification loss uses the same CB-BCE formulation, applied
to paratope probabilities and labels. For contact prediction,
$\mathcal{L}_c$ is a masked focal BCE loss with focusing parameter $\gamma=1$;
the masked BCE and masked focal BCE formulations are provided in
Appendix~\ref{app:training}, Eqs.~\eqref{eq:masked-bce}
and~\eqref{eq:masked-focal-bce}. We additionally use an auxiliary five-class
distance loss, $\mathcal{L}_{\mathrm{dist}}$, with bin boundaries at
$4$, $8$, $16$, and $32\,\text{\AA}$. For each classification loss, we first
average over examples within each observed class of each complex, then
average equally over the observed classes, and finally average equally
over complexes. The complete training objective is given in
Appendix~\ref{app:training}, Eq.~\eqref{eq:appendix-loss}.

\subsection{Experimental settings}

\paragraph{Data and splits.}
We evaluate EPIC and baselines on a 3,663-complex SAbDab2 structural cohort
\citep{capel2026sabdab2}. We use the official SAbDab2 \textit{ab-ag} split and evaluate all methods on the same test split using the same label definitions, validity masks, and metric aggregation protocol. Additionally, we evaluate our model on
AsEP~\citep{liu2024asep} to assess out-of-distribution generalization
across sequence-identity groups (Appendix~\ref{app:asep}).
For each antibody--antigen residue pair, we set $Y_{ij}=1$ when
the minimum heavy-atom distance between residues $i$ and $j$ is at most
$4.5$~\AA{}. Applying this rule over the complete Cartesian candidate
grid yields 190,509,766 candidate pairs, including 143,756 positive contacts.
The corresponding residue-level labels of paratopes and epitopes are directly derived from the contact matrix, details of model training and evaluation are provided in the Appendix:
\begin{equation}
y_i^{\mathrm{para}}
=
\bigvee_j Y_{ij},
\qquad
y_j^{\mathrm{epi}}
=
\bigvee_i Y_{ij}.
\label{eq:residue-labels}
\end{equation}

\section{Results}

Table~\ref{tab:main-perf} summarizes EPIC's performance across the three
interface prediction tasks. Using sequence-derived inputs, EPIC achieves
the highest contact AUROC and recall among the evaluated methods,
exceeding ImaPEp by 21.6 and 3.5 percentage points, respectively.
For paratope prediction, EPIC achieves AUROC of 0.9540 versus 0.9514 for Paraplume, with similar recall (0.7464 versus 0.7485). Epitope prediction remains more challenging: EPIC achieves lower AUROC
and AUPRC than the strongest structure-informed baselines. The
relatively high epitope recall should be interpreted in the context of
the evaluation protocol: recall is computed globally at a selected
operating point, whereas AUROC and AUPRC are evaluated per complex.
At matched recall, EPIC's epitope precision is approximately
$1.4\times$ the positive prevalence (Appendix~\ref{app:matched}),
indicating limited enrichment.


\begin{table}[htbp]
\caption{Performance on SAbDab2 across contact, epitope, and paratope
prediction. All methods are evaluated using the same split and protocol.
Structure denotes experimentally determined structures; ``--'' indicates
unsupported tasks.}
\centering

\resizebox{\textwidth}{!}{
\renewcommand{\arraystretch}{1.1}
\begin{tabular}{c|c|ccc|ccc|ccc}
\hline\hline

\multirow{2}{*}{Input modality}
& \multirow{2}{*}{Method}
& \multicolumn{3}{c|}{Contact}
& \multicolumn{3}{c|}{Epitope}
& \multicolumn{3}{c}{Paratope} \\

\cline{3-5}
\cline{6-8}
\cline{9-11}

&
& AUROC & AUPRC & Recall
& AUROC & AUPRC & Recall
& AUROC & AUPRC & Recall \\

\hline

Structure-only & ImaPEp
& 0.7374 & \textbf{0.0957} & 0.3481
& - & - & - 
& - & - & - \\ 

\hline

\multirow{3}{*}{Structure + sequence} & DiscoTope-3.0
& - & - & -
& 0.6862 & 0.2577 & 0.5346
& - & - & - \\

& EpiFormer
& - & - & -
& 0.8008 & 0.2775 & 0.4785
& - & - & - \\

& MIPE
& - & - & -
& \textbf{0.8074} & \textbf{0.2804} & 0.5523
& 0.8811 & 0.6892 & \textbf{0.7954} \\

\hline

\multirow{4}{*}{Sequence-only} & SPPIDER-seq
& - & - & - 
& 0.6718 & 0.1454 & 0.5339
& 0.9486 & 0.6511 & 0.7313 \\

& ParaDeep
& - & - & -
& - & - & -
& 0.9089 & 0.5833 & 0.7349 \\

& Paraplume
& - & - & -
& - & - & -
& 0.9514 & \textbf{0.7319} & 0.7485 \\

& \textbf{EPIC}
& \textbf{0.9531} & 0.0761 & \textbf{0.3832}
& 0.6572 & 0.2327 & \textbf{0.6097}
& \textbf{0.9540} & 0.6962 & 0.7464 \\

\hline\hline
\end{tabular}
}
\label{tab:main-perf}
\end{table}

Given AsEP's overlap with SAbDab2 training data, we assess OOD performance on 412 complexes below 0.5 sequence identity to the training set. Epitope AP is 0.186, versus 0.316 at identity $\geq0.9$, indicating weaker generalization to less similar complexes (Appendix~\ref{app:asep}). Scores are not directly comparable with SAbDab2 because AsEP evaluates only antibody CDRs and antigen surface residues.

\section{Conclusion}

We presented EPIC, a unified framework that jointly predicts
antibody--antigen contacts, paratopes, and epitopes from sequence-derived
representations and geometry. Its Geometry-Aware Interleaved Interaction
Block integrates PLM embeddings with local intra-chain geometry, while
a Symmetric Low-Rank Pair Decoder models cross-chain interactions to
guide bidirectional information exchange and support residue-level
predictions. Joint supervision connects the three tasks through a shared
interface representation. On SAbDab2, EPIC achieves the highest contact
AUROC and recall among the evaluated methods and paratope AUROC
comparable to a dedicated sequence-only predictor, although its epitope
AUROC and AUPRC remain below those of the strongest structure-informed
baselines.
Several limitations remain. Sparse contact labels pose challenges for
learning and calibration, and performance decreases on low-identity
AsEP complexes (Appendix~\ref{app:asep}), highlighting the need for
better out-of-distribution generalization. Predicted monomer structures
may also fail to capture binding-induced conformational changes and
flexible interfaces. The sensitivity of EPIC to backbone prediction
quality has not yet been systematically evaluated. Future work will
focus on learning under sparse supervision, generalization across
more diverse binding partners and structural distributions, and modeling
structural uncertainty and conformational variability.

\bibliographystyle{plainnat}
\bibliography{references}
\appendix

\section{Experimental Setup and Evaluation Protocol}

\subsection{Data Splitting, Structural Deduplication, and Label Definition}

The processed SAbDab2 subset used in this study contains 3,663 antibody--antigen complex instances derived from 2,548 distinct PDB entries. We adopt the \textit{ab-ag} split provided by SAbDab2, comprising 2,887 training complexes, 321 validation complexes, and 455 held-out test complexes. The split is constructed by first clustering antibodies and antigens separately according to sequence similarity. On the antibody side, clustering is performed based on CDRH3, CDRH123, and CDRL123. On the antigen side, protein antigens are clustered using a 40\% sequence-identity threshold, whereas peptide, DNA, and RNA antigens use an 80\% threshold. Structural instances sharing any underlying cluster are subsequently grouped into connected components, and all instances within the same connected component are assigned to the same data partition. The training set is used to optimize model parameters, the validation set is used for training-time monitoring and checkpoint selection, and the held-out test set is used exclusively for final performance evaluation and does not participate in model selection.

For antibody residue $i$ and antigen residue $j$, we define $Y_{ij}=1$ if the minimum distance between any non-hydrogen atom of residue $i$ and any non-hydrogen atom of residue $j$ in the native complex structure is no greater than $4.5\,\text{\AA}$, and $Y_{ij}=0$ otherwise. The model computes contact logits over the full $L_{\mathrm{Ab}}\times L_{\mathrm{Ag}}$ Cartesian candidate grid, with padded positions excluded by a candidate mask. Residue-level labels are derived from the same contact matrix:

\begin{equation}
y_i^{\mathrm{para}}
=
\bigvee_jY_{ij},
\qquad
y_j^{\mathrm{epi}}
=
\bigvee_iY_{ij}.
\label{eq:appendix-labels}
\end{equation}

\begin{table}[h]
 \centering\caption{Dataset statistics for three prediction tasks on
  SAbDab2. For paratope and epitope prediction, positive and negative counts refer to residues;for contact
  prediction, they refer to antibody--antigen residue pairs.}
  \label{tab:dataset_statistics}
  \renewcommand{\arraystretch}{1.15}
  \setlength{\tabcolsep}{6pt}

  \resizebox{\linewidth}{!}{%
\begin{tabular}{c|c|r|rr|r}
  \hline\hline & Split & \# Samples & Positive & Negative & Positive Ratio (\%) \\
  \hline\multirow{3}{*}{Paratope}
  & Train &2{,}887 &50{,}300 &532{,}564 &8.6298 \\
  & Valid &321 &6{,}138 &56{,}558 &9.7901 \\
  & Test &455 &8{,}670 &81{,}268 &9.6400 \\
  \hline\multirow{3}{*}{Epitope}
  & Train &2{,}887 &47{,}815 &735{,}935 &6.1008 \\
  & Valid &321 &5{,}817 &78{,}097 &6.9321 \\
  & Test &455 &7{,}968 &89{,}284 &8.1931 \\
  \hline\multirow{3}{*}{Contact}
  & Train &2{,}887 &110{,}155 &156{,}061{,}683 &0.0705 \\
  & Valid &321 &13{,}815 &15{,}850{,}701 &0.0871 \\
  & Test &455 &19{,}786 &18{,}453{,}626 &0.1071 \\
  \hline\hline\end{tabular}
}
  \end{table}

\subsection{Training Configuration and Model Selection}
\label{app:training}

The model uses frozen ESM-2 embeddings, a residue dimension of 128, two intra-chain encoder layers, and eight attention heads. Training uses bf16 precision, $0.1$ dropout, the AdamW optimizer, a learning rate of $3\times10^{-4}$, a weight decay of $10^{-4}$, and a batch size of 1. Experiments use random seeds $17$, $29$, and $43$, train for at most 20 epochs, and apply early stopping when the validation metric does not improve for 5 consecutive epochs.

The joint loss is
\begin{equation}
\mathcal{L}
=
\mathcal{L}_c
+
0.1\mathcal{L}_{\mathrm{dist}}
+
0.1\mathcal{L}_p
+
0.5\mathcal{L}_e,
\qquad
\mathcal{L}_e
=
\mathcal{L}_{\mathrm{CB\text{-}BCE}}^e
+
\mathcal{L}_{\mathrm{Dice}}^e
+
0.2\mathcal{L}_{\mathrm{cond}}^e.
\label{eq:appendix-loss}
\end{equation}

Binary losses use residue masks $m_i^{\mathrm{Ab}}$, $m_j^{\mathrm{Ag}}$ and the candidate-pair mask $M_{ij}$. A pair is valid when $M_{ij}=1$; padding, invalid residues, and excluded pairs do not contribute to contact loss, contact aggregation, or evaluation. Residue-level losses use only valid residue positions. Within each complex, losses are averaged separately over the observed positive and negative classes, then equally across those classes. The resulting losses are averaged equally across complexes.

Specifically, $\mathcal{L}_p$ and $\mathcal{L}_{\mathrm{CB\text{-}BCE}}^e$ use masked BCE and masked class-balanced BCE, respectively, while $\mathcal{L}_c$ uses masked focal BCE with $\gamma=1$. Given logits $s$, binary labels $y$, and the corresponding mask $m$, the masked binary loss is computed only at positions where $m=1$:
\begin{equation}
\ell_{\mathrm{BCE}}(s,y)
=
-y\log\sigma(s)
-(1-y)\log\!\left(1-\sigma(s)\right),
\label{eq:masked-bce}
\end{equation}
\begin{equation}
\ell_{\mathrm{focal}}(s,y)
=
\left(1-p_t\right)^{\gamma}
\ell_{\mathrm{BCE}}(s,y),
\qquad
p_t=
y\sigma(s)+(1-y)\left(1-\sigma(s)\right).
\label{eq:masked-focal-bce}
\end{equation}

The auxiliary distance loss $\mathcal{L}_{\mathrm{dist}}$ is a five-class inter-chain classification loss with boundaries at $4$, $8$, $16$, and $32\,\text{\AA}$. The paratope classification term uses the same class-averaging procedure as $\mathcal{L}_{\mathrm{CB\text{-}BCE}}^e$, applied to paratope predictions and labels.

To mitigate class imbalance in epitope prediction and further constrain the overall proportion of epitope predictions within each complex, the epitope loss augments the masked class-balanced BCE with a Dice auxiliary loss and a conditional-proportion auxiliary loss:
\begin{equation}
\begin{aligned}
\mathcal{L}_{\mathrm{Dice}}^e
&=
\frac{1}{B}
\sum_b
\left[
1-
\frac{
2\sum_r m_{br}^{\mathrm{Ag}}\pi_{br}y_{br}
+\varepsilon
}{
\sum_r m_{br}^{\mathrm{Ag}}\pi_{br}
+
\sum_r m_{br}^{\mathrm{Ag}}y_{br}
+
\varepsilon
}
\right],
\\
\mathcal{L}_{\mathrm{cond}}^e
&=
\frac{1}{B}
\sum_b
\left|
\frac{
\sum_r m_{br}^{\mathrm{Ag}}\pi_{br}
}{
\sum_r m_{br}^{\mathrm{Ag}}
}
-
\frac{
\sum_r m_{br}^{\mathrm{Ag}}y_{br}
}{
\sum_r m_{br}^{\mathrm{Ag}}
}
\right|.
\end{aligned}
\label{eq:epitope-auxiliary-losses}
\end{equation}

The mask $m_{br}^{\mathrm{Ag}}$ identifies valid antigen residues, and $\pi_{br}$ and $y_{br}$ are the predicted epitope probability and label for residue $r$ in complex $b$. Dice loss measures prediction--label overlap; conditional-proportion loss penalizes the difference between predicted and true epitope fractions within each complex. We use $\varepsilon=10^{-6}$ for numerical stability, and $B$ denotes batch size.

Validation losses, calibration, and metrics use the same validity masks as training. Invalid positions are excluded from validation statistics and checkpoint selection.

For complexes without positive contacts, only the negative-class loss actually observed within the masked region is computed, without constructing additional positive samples. Checkpoints are selected on the validation set only; the test split is not involved in this process. Training a single model requires one RTX 4090, bf16 precision, and batch size one, for 21.33 aggregate GPU-hours; a checkpoint has 2,395,374 parameters, and inference is a single forward pass per complex.

\subsection{Evaluation Metrics}

We evaluate the model using AUROC, AUPRC, and Recall.
AUROC and AUPRC are evaluated on a \emph{per-complex} basis: the corresponding metric is first computed independently for each antibody--antigen complex and then averaged across complexes.
This evaluation protocol assigns equal weight to each complex and prevents complexes containing more residues from disproportionately dominating the reported performance.

For task $t$, let $\mathcal{E}^{\mathrm{AUROC}}_t$ denote the set of complexes for which AUROC is well defined. The reported AUROC is computed as
\begin{equation}
\operatorname{AUROC}_t
=
\frac{1}{|\mathcal{E}^{\mathrm{AUROC}}_t|}
\sum_{n \in \mathcal{E}^{\mathrm{AUROC}}_t}
\operatorname{AUROC}\left(y_n^{(t)}, s_n^{(t)}\right).
\label{eq:auroc}
\end{equation}

Similarly, let $\mathcal{E}^{\mathrm{AP}}_t$ denote the set of complexes containing at least one positive label. The reported AUPRC corresponds to the mean per-complex average precision (AP):
\begin{equation}
\operatorname{AUPRC}_t
=
\frac{1}{|\mathcal{E}^{\mathrm{AP}}_t|}
\sum_{n \in \mathcal{E}^{\mathrm{AP}}_t}
\operatorname{AP}\left(y_n^{(t)}, s_n^{(t)}\right).
\label{eq:auprc}
\end{equation}
Here, $\operatorname{AP}(\cdot)$ denotes average precision computed from the precision--recall curve.

In contrast to AUROC and AUPRC, Recall is computed globally by aggregating predictions over all residues in the evaluation set rather than averaging over individual complexes:
\begin{equation}
\operatorname{Recall}_t
=
\frac{\mathrm{TP}_t}
{\mathrm{TP}_t + \mathrm{FN}_t}.
\label{eq:recall}
\end{equation}
Here, $\mathrm{TP}_t$ and $\mathrm{FN}_t$ denote the total numbers of true-positive and false-negative residues, respectively, across the entire evaluation set. Recall is aggregated globally rather than per complex so that it follows the reporting convention of the SAbDab2 benchmark and of the original publications of the compared methods, whereas AUROC and AUPRC are averaged per complex to prevent larger complexes from dominating. The same aggregation conventions are applied to every method. Per-complex AP and globally aggregated recall summarize different aspects of performance and should not be interpreted as a single precision--recall pair. Additional operating-point analyses explicitly report pooled precision and recall computed from the same predictions.

{
\section{Matched-Protocol Baseline Comparisons}
\label{app:matched}

All methods in Table~\ref{tab:main-perf} use the same 455 SAbDab2 \textit{ab-ag} test complexes, labels, validity masks, and evaluation protocol. AUROC and AP are averaged per complex; recall is pooled across complexes. The supplementary comparisons use the same protocol; confidence-interval procedures are defined in Appendix~\ref{app:uncertainty}. EpiFormer was retrained in its published geometric-only configuration using experimental bound-complex backbones, three seeds, and validation-selected checkpoints. Paraplume's released model was evaluated unchanged; 69 test complexes overlap its training PDBs, so results are also reported on the 386 non-overlapping complexes. EPIC uses OpenDDE-predicted monomer geometry. Supplementary EPIC results use independent retraining because the submitted checkpoint could not be restored exactly, and their absolute values differ from Table~\ref{tab:main-perf}. MIPE was evaluated under the same main-table protocol but was not additionally retrained for this comparison.

The independently retrained EPIC achieves paratope AP of 0.671 versus 0.387 for EpiFormer. On the 386 complexes without overlap with Paraplume's training data, EPIC's paratope AP is lower by 0.034, with the confidence interval excluding zero. At epitope recall $0.6097$, EPIC achieves precision of $0.117$, compared with $0.282$ for EpiFormer. EPIC's precision is approximately $1.4\times$ the positive prevalence of $0.082$, and EpiFormer's precision is $2.4\times$ EPIC's.

The epitope recall of $0.6097$ in Table~\ref{tab:main-perf} describes a selected operating point, not ranking discrimination. At threshold $0.5$, recall is $0.19$ for the full retrained model, $0.25$ without either epitope auxiliary loss, $0.26$ with Dice loss only, and $0.30$ with conditional-proportion loss only. Matched-recall precision remains similar across these variants, and none of the contrasts is statistically supported. These experiments do not establish an effect of the auxiliary losses on recall. The threshold is applied to the epitope probabilities in Eq.~\eqref{eq:residue-readouts}.

\begin{table}[htbp]

\caption{Matched-protocol comparison on the 455 SAbDab2 test complexes. EPIC is the retrained model with OpenDDE geometry (3 seeds); differences are EPIC minus baseline with paired PDB-block bootstrap 95\% intervals.}
\centering
\renewcommand{\arraystretch}{1.1}
\resizebox{\linewidth}{!}{%
\begin{tabular}{l|l|c|c|c}
\hline\hline
Baseline & Metric & EPIC & Baseline & Difference \\
\hline
\multirow{4}{*}{EpiFormer} & Epitope AP & 0.214 & 0.372 & $-0.158$ [$-0.178$, $-0.139$] \\
& Epitope AUROC & 0.614 & 0.776 & $-0.162$ [$-0.181$, $-0.143$] \\
& Epitope precision at recall 0.1 & 0.183 & 0.497 & -- \\
& Epitope precision at recall 0.6097 & 0.117 & 0.282 & -- \\
& Paratope AP & 0.671 & 0.387 & $+0.284$ [$+0.263$, $+0.304$] \\
\hline
\multirow{2}{*}{Paraplume} & Paratope AP, all 455 & 0.671 & 0.710 & $-0.039$ [$-0.063$, $-0.014$] \\
& Paratope AP, 386 without training overlap & 0.658 & 0.691 & $-0.034$ [$-0.062$, $-0.004$] \\
\hline\hline
\end{tabular}
}
\label{tab:matched}
\end{table}
}

{
\section{Component Ablations}
\label{app:ablation}

We trained two independent sets of ablation models on the official SAbDab2 split, each with seeds $17$, $29$, and $43$. Campaign A includes 36 models: the full model and 11 variants, each trained with three seeds and without the distance auxiliary loss. Campaign B includes 39 models: an independent implementation of the Section~3 equations, 11 variants, and a matched variant without the distance auxiliary loss, each trained with three seeds. All variants use a common initialization protocol and validation-based checkpoint selection.

Table~\ref{tab:ablation} reports $\Delta=\text{full}-\text{ablation}$ in per-complex AP; positive values indicate lower AP after removing a component. A contrast is marked supported ($*$) when all three seeds agree in sign and its simultaneous 95\% confidence interval excludes zero. Intervals use paired resampling over PDB-entry blocks and account for the family of contrasts. Other contrasts are classified as inconclusive.

\begin{table}[htbp]

\caption{Component ablations, $\Delta = \text{full} - \text{ablation}$ in per-complex AP ($*$: all seeds agree in sign and the simultaneous 95\% interval excludes zero; brackets give that interval). Positive values mean the removed component helps. These campaigns are independent retrainings, so their absolute values are not comparable to Table~\ref{tab:main-perf}.}
\centering
\resizebox{\textwidth}{!}{
\renewcommand{\arraystretch}{1.15}
\begin{tabular}{l|l|c|c}
\hline\hline
Component removed & Task & Campaign A & Campaign B \\
\hline
\multirow{3}{*}{Predicted-geometry branch}
& epitope  & $+0.031$ [$+0.011$, $+0.051$]$^*$ & $+0.025$ [$+0.008$, $+0.043$]$^*$ \\
& paratope & $+0.006$ [$-0.006$, $+0.018$]     & $+0.018$ [$+0.005$, $+0.032$]$^*$ \\
& contact  & $+0.0045$ [$+0.0006$, $+0.0085$]$^*$ & $+0.0031$ [$-0.0002$, $+0.0064$] \\
\hline
\multirow{2}{*}{Residue-level supervision (contact-only training)}
& paratope & $+0.032$ [$+0.014$, $+0.049$]$^*$ & $+0.040$ [$+0.023$, $+0.058$]$^*$ \\
& epitope  & $-0.000$ [$-0.019$, $+0.018$]     & $+0.001$ [$-0.020$, $+0.023$] \\
\hline
\multirow{2}{*}{Contact supervision (residue-only training)}
& contact  & $+0.018$ [$+0.013$, $+0.023$]$^*$ & $+0.017$ [$+0.013$, $+0.022$]$^*$ \\
& epitope  & $+0.010$ [$-0.007$, $+0.026$]     & $+0.011$ [$-0.008$, $+0.029$] \\
\hline
\multirow{2}{*}{Contact gate (content-only cross-attention)}
& paratope & $+0.021$ [$+0.008$, $+0.034$]$^*$ & $+0.007$ [$-0.005$, $+0.018$] \\
& contact, epitope & \multicolumn{2}{c}{inconclusive} \\
\hline
Cross-attention (removed entirely) & paratope
& $+0.026$ [$+0.011$, $+0.042$]$^*$ & $+0.016$ [$-0.001$, $+0.032$] \\
\hline
\multirow{2}{*}{Low-rank pair decoder (unary $+$ bias)}
& contact  & $+0.001$ [$-0.003$, $+0.004$] & $-0.001$ [$-0.004$, $+0.003$] \\
& paratope & $-0.002$ [$-0.020$, $+0.015$] & $-0.017$ [$-0.030$, $-0.004$] \\
\hline
Rank $128 \to 1$ & all tasks & \multicolumn{2}{c}{inconclusive} \\
\hline
Contact-marginal residue readout (unary readout) & all tasks & \multicolumn{2}{c}{inconclusive} \\
\hline
Epitope Dice $+$ proportion losses & epitope
& $+0.006$ [$-0.007$, $+0.019$] & $-0.000$ [$-0.019$, $+0.018$] \\
\hline
Distance auxiliary & epitope & -- & $+0.011$ [$-0.006$, $+0.028$] \\
\hline\hline
\end{tabular}
}
\label{tab:ablation}
\end{table}

The contact-only and residue-only variants also use different validation metrics for checkpoint selection, so these comparisons assess training regimes rather than isolated loss terms. The \texttt{no\_geometry\_branch} variant removes both predicted geometry and geometry-aware attention, measuring their joint contribution. Separating these contributions would require a variant that incorporates the same geometric features through a simpler mechanism, such as an additive pair bias; this variant was not evaluated.

Removing the predicted-geometry branch reduces per-complex epitope AP by approximately 0.03 in both campaigns, corresponding to an approximately $14\%$ relative improvement from retaining the branch. This is the only architectural contribution supported in both campaigns. Removing residue-level supervision reduces paratope AP, and removing contact supervision reduces contact AP; the effect of contact supervision on epitope AP is not statistically supported. Neither campaign establishes an accuracy benefit from the low-rank pair decoder over a unary decoder, the contact-marginal residue readout, or the epitope auxiliary losses. Paratope improvements from the contact gate and cross-attention are supported in Campaign A but not Campaign B.
}

{
\section{Cross-Task Consistency}
\label{app:consistency}

For each test complex, we compare residue-head predictions with contact-derived marginals computed using Eq.~\ref{eq:residue-readouts} (Table~\ref{tab:consistency}). Their rank correlations are $\rho\approx0.97$--$0.99$. Contact-derived epitope scores achieve AP comparable to the epitope head (0.217 versus 0.214). Removing contact evidence from the readouts leaves rank agreement similar, while removing contact supervision reduces paratope rank agreement to $\rho=+0.17$ and gives contact-derived paratope AP of 0.206 versus 0.670 for the residue head. These comparisons support the contribution of joint supervision to cross-task agreement.

\begin{table}[htbp]

\caption{Cross-task consistency on the 455 test complexes, 3 seeds. The head--marginal $\rho$ is the per-complex rank correlation between a residue head and the contact map's own marginal, and the marginal-alone columns score residues using only that marginal. Results use the retrained models described in Appendix~\ref{app:ablation}; their absolute values differ from Table~\ref{tab:main-perf}.}
\centering
\resizebox{\textwidth}{!}{
\renewcommand{\arraystretch}{1.1}
\begin{tabular}{l|ccc|ccc}
\hline\hline
\multirow{2}{*}{Condition}
& \multicolumn{3}{c|}{Epitope}
& \multicolumn{3}{c}{Paratope} \\
\cline{2-4}\cline{5-7}
& head--marginal $\rho$ & AP, head & AP, marginal alone
& head--marginal $\rho$ & AP, head & AP, marginal alone \\
\hline
Full model                             & $+0.97$ & 0.214 & 0.217 & $+0.99$ & 0.671 & 0.644 \\
Contact evidence removed from readouts & $+0.96$ & 0.215 & 0.221 & $+0.97$ & 0.677 & 0.641 \\
No contact supervision (residue-only)  & $+0.75$ & 0.204 & 0.188 & $+0.17$ & 0.670 & 0.206 \\
No residue supervision (contact-only)  & $+0.98$ & 0.213 & 0.217 & $+0.98$ & 0.631 & 0.642 \\
\hline\hline
\end{tabular}
}
\label{tab:consistency}
\end{table}
}

{
\section{Training--Test Antigen Similarity}
\label{app:holdout}

None of the 455 test complexes shares an antigen, antibody, or CDRH3 cluster with the training set. Every test antigen has local-alignment identity below 50\% to every training antigen, normalized by test-antigen length (median 20\%, 90th percentile 26\%). The main-table results therefore evaluate antigens from clusters absent from training.

Test antigens with lower training-set similarity tend to be longer ($\rho=-0.28$) and have lower epitope prevalence and lower epitope and contact AP. After normalizing AP by prevalence, neither task shows a statistically supported association with sequence similarity (epitope Spearman $\rho=0.04$, $p=0.38$; contact $\rho=0.005$, $p=0.91$). A regression controlling for prevalence and antigen length also yields a similarity coefficient whose PDB-block bootstrap interval includes zero. The split contains no antigens closely related to training antigens and therefore cannot evaluate that regime. Generalization to unseen antibody families and conformationally flexible interfaces has not been separately evaluated. Independently predicted monomer backbones may not capture binding-induced conformational changes.
}

{
\section{Out-of-Distribution Evaluation on AsEP}
\label{app:asep}

To complement the SAbDab2 training--test similarity analysis (Appendix~\ref{app:holdout}), we evaluate the frozen SAbDab2-trained EPIC checkpoints on 1,553 AsEP complexes~\citep{liu2024asep}. Both datasets derive from SAbDab and contain substantial sequence overlap: median identity to the SAbDab2 training set is 0.97, and 412 complexes (27\%) have identity below 0.5. Table~\ref{tab:asep} reports performance by sequence-identity group.

Epitope AP is 0.316 for complexes with sequence identity $\geq0.9$ and 0.186 for the 412 complexes below 0.5 identity. In the low-identity group, epitope and contact AP are $1.9\times$ and $2.9\times$ their respective prevalences, compared with $2.6\times$ and $20\times$ on the SAbDab2 test set. AsEP evaluates antibody CDRs and antigen surface residues, whereas EPIC is trained on full chains. These differences limit direct comparison with Table~\ref{tab:main-perf}; comparisons between identity groups use the same AsEP evaluation setting.

\begin{table}[htbp]

\caption{Out-of-distribution evaluation on AsEP. The frozen SAbDab2-trained EPIC is scored on all 1,553 AsEP complexes, stratified by sequence identity to the SAbDab2 training set; the three main strata are disjoint, and the $<0.3$ row is a subset of the $<0.5$ stratum. Each cell reports per-complex AP, with the positive prevalence of the stratum in parentheses. Absolute values are not comparable to Table~\ref{tab:main-perf} because AsEP restricts the antibody axis to CDR residues and the antigen axis to surface residues.}
\centering
\renewcommand{\arraystretch}{1.1}
\resizebox{\linewidth}{!}{%
\begin{tabular}{l|r|c|c|c}
\hline\hline
Identity to SAbDab2 train & $n$ & Contact AP (prev.) & Epitope AP (prev.) & Paratope AP (prev.) \\
\hline
$<0.5$                         & 412 & 0.012 (0.004) & 0.186 (0.099) & 0.450 (0.322) \\
\quad of which $<0.3$          & 34  & 0.009 (0.004) & 0.164 (0.096) & 0.412 (0.294) \\
$0.5$--$0.9$                   & 187 & 0.011 (0.003) & 0.187 (0.082) & 0.414 (0.301) \\
$\geq 0.9$                     & 954 & 0.021 (0.004) & 0.316 (0.108) & 0.443 (0.320) \\
\hline\hline
\end{tabular}
}
\label{tab:asep}
\end{table}
}

{
\section{Contact Ranking at Practical Operating Points}
\label{app:topk}

Positive contacts constitute $0.0705\%$ of training pairs. EPIC achieves higher contact AUROC and recall than ImaPEp but lower AUPRC (Table~\ref{tab:main-perf}). The 455 test complexes contain $19{,}786$ positive pairs among $18{,}473{,}412$ candidates, giving a pooled prevalence of $0.107\%$. Table~\ref{tab:topk} reports top-ranked contact precision and recall for the retrained models used in Appendix~\ref{app:ablation}. Complexes without positive pairs contribute zero precision, and $L_{\min}$ denotes the shorter chain length.

\begin{table}[htbp]

\caption{Contact ranking at practical budgets per complex. Approximate enrichment is calculated from the displayed mean per-complex precision divided by the pooled prevalence ($19{,}786/18{,}473{,}412\approx0.107\%$), then rounded to the nearest integer. Values are averaged over the three seeds of the retrained ablation model and are not comparable to Table~\ref{tab:main-perf}.}
\centering
\renewcommand{\arraystretch}{1.15}
\resizebox{\linewidth}{!}{%
\begin{tabular}{l|c|c|c|c}
\hline\hline
Ranking budget per complex & Precision & Recall & Enrichment & True contacts recovered \\
\hline
top 10               & $0.030$ & $0.007$ & ${\sim}28\times$ & $0.30$ \\
top 50               & $0.026$ & $0.031$ & ${\sim}24\times$ & $1.3$ \\
top $L_{\min}$       & $0.023$ & $0.068$ & ${\sim}21\times$ & $2.9$ \\
top $1\%$ of pairs   & $0.019$ & $0.138$ & ${\sim}18\times$ & $5.9$ \\
\hline\hline
\end{tabular}
}
\label{tab:topk}
\end{table}

Pooled precision is $0.016$ at $10\%$ recall and $0.008$ at $50\%$ recall; no threshold achieves $5\%$ pooled precision at non-trivial recall. Top-ranked contacts show approximately $18$--$28$-fold enrichment above prevalence, but most remain false positives. These predictions may help prioritize candidate interface regions or provide ranking priors for docking and restraint weighting, but their precision is insufficient for high-confidence residue-pair restraints. Under this class imbalance, AUROC should be interpreted alongside precision-based metrics.
}

{
\section{Qualitative Case Studies}
\label{app:cases}
Figure~\ref{fig:cases} compares the interface predictions of EPIC and
ImaPEp on two complexes. For 6WAR, EPIC recovers more native contacts
and paratope residues, with the same number of recovered epitope
residues. For 8VC7, EPIC recovers more contacts and paratope residues
but fewer epitope residues. These examples illustrate that improved
contact recovery does not necessarily increase residue-level epitope
recovery. The aggregate comparisons are reported in
Table~\ref{tab:main-perf}.

\begin{figure}[htbp]
    \centering
    \includegraphics[width=0.5\textwidth]{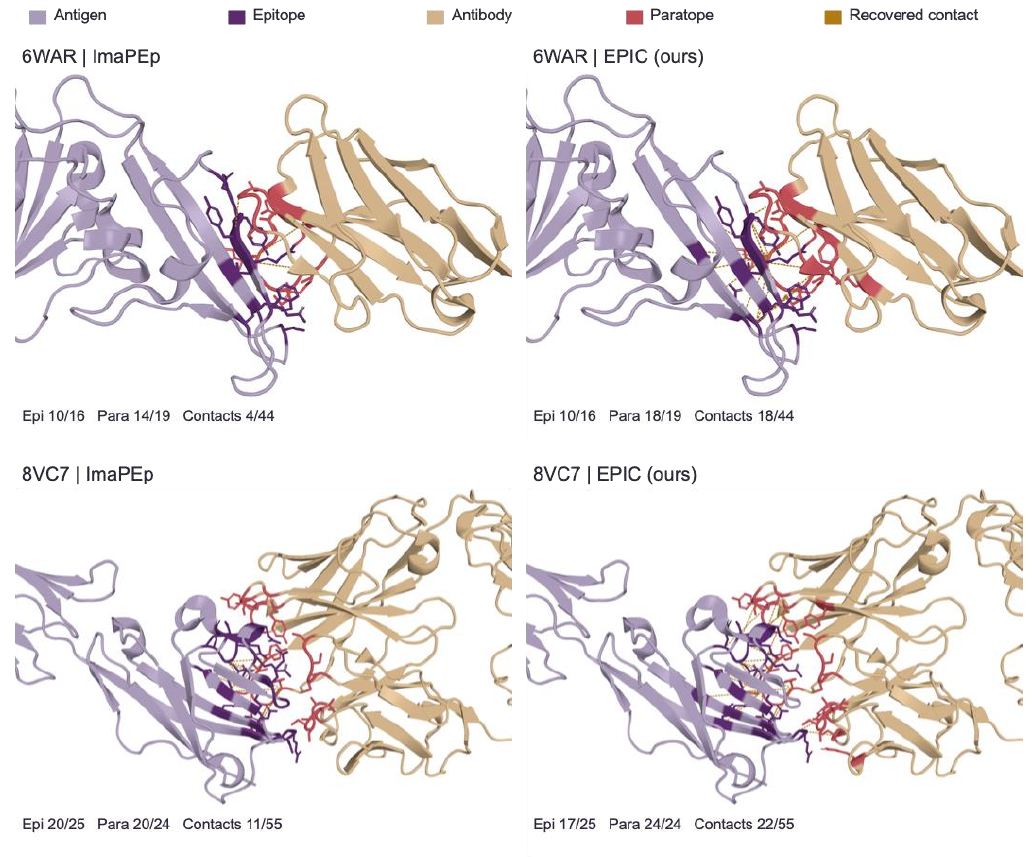}
    \caption{
    \textbf{Interface prediction examples for 6WAR and 8VC7.}
    ImaPEp predictions are shown on the left and EPIC predictions on
    the right. EPIC recovers more contacts and
    paratope residues in both examples, while epitope recovery is
    unchanged for 6WAR and lower for 8VC7.
    }
    \label{fig:cases}
\end{figure}
}

{
\section{Statistical Uncertainty}
\label{app:uncertainty}

Confidence intervals use a paired bootstrap with $10{,}000$ replicates over $257$ PDB-entry blocks, keeping complexes from the same PDB entry together. Per-complex scores are averaged over three seeds before resampling, and intervals for each family of contrasts are simultaneous across that family. Seed variability is reported separately as the standard deviation of mean per-complex scores across the three seeds.

For the retrained model whose per-complex AP is used in Appendix~\ref{app:ablation} and Appendix~\ref{app:matched}, the metrics and their intervals are: contact AP $0.0219$ [$0.0191$, $0.0248$], epitope AP $0.214$ [$0.197$, $0.233$], and paratope AP $0.671$ [$0.649$, $0.693$]; the corresponding seed standard deviations are $0.001$, $0.007$, and $0.011$, and the seed standard deviation of per-complex AUROC is at most $0.008$ for every task.

The checkpoint used for Table~\ref{tab:main-perf} could not be restored exactly, so the ablation, ranking, and uncertainty analyses use independently retrained models. The reported intervals characterize these models and do not quantify uncertainty in the main-table values. All operating points, calibration maps, and thresholds were fitted on validation data and fixed before test evaluation; test results were not used for selection.
}

\newpage

\end{document}